\pdfoutput=1
\documentclass[runningheads]{llncs}

\usepackage{hyperref}
\usepackage{amsmath,amssymb}
\usepackage{stmaryrd}
\usepackage{enumitem}

\AtBeginDocument{\renewcommand{\doi}[1]{\url{https://doi.org/#1}}}

\renewcommand{\emptyset}{\varnothing}
\def\setminus{-}

\newcommand{\nat}{\mathbb{N}}
\newcommand{\fun}[1]{\mathrm{#1}}
\newcommand{\funap}[2]{#1(#2)}
\newcommand{\ivec}[1]{\mathbf{#1}}
\newcommand{\redr}[1]{\mathrel{{\rightarrow}_{#1}}}
\newcommand{\moves}[1]{\llbracket#1\rrbracket}
\newcommand{\interpreta}[2]{\moves{#1,#2}}

\newcommand{\signature}{\mathcal{F}}
\newcommand{\vars}{\mathcal{V}}
\newcommand{\terms}[2]{\mathit{T\!er}(#1,#2)}
\newcommand{\disjointunion}{\uplus}
\newcommand{\funinterp}[2][]{[#2]_{#1}}
\newcommand{\interp}[3][]{\interpreta{#2}{#3}_{#1}}
\newcommand{\gtalgebra}[1]{\mathrel{>_{#1}}}
\newcommand{\ordertypes}{\funap{U}}
\newcommand{\natsum}{\mathbin{\#}}
\newcommand{\lex}{\mathrm{lex}}
\newcommand{\gtlex}{>_{\lex}}
\newcommand{\dependentproduct}[2]{{#1}_{#2}}
\newcommand{\Eset}[2]{E(#1, #2)}

\begin{document}

\title{On the Modularity of Total Termination}

\author{J\"{o}rg Endrullis\inst{1} \and Maria C.F. Ferreira \and Femke van Raamsdonk\inst{1}}

\authorrunning{J.~Endrullis, M.C.F.~Ferreira, F.~van~Raamsdonk}

\institute{%
  Vrije Universiteit Amsterdam, The Netherlands \\
  \email{\{j.endrullis,f.van.raamsdonk\}@vu.nl}
}
\maketitle

\begin{abstract}
  \noindent
  A term rewriting system is totally terminating
  if its termination can be shown via an interpretation in a total well-founded order.
  Ferreira and Zantema asked whether the disjoint union of two totally terminating systems is again totally terminating.
  This is Problem~\#86 of the RTA List of Open Problems.
  We show that the answer is \emph{yes} for systems with countably many rules,
  as well as for systems with only finitely many non-constant function symbols.
  In general, however, the answer is \emph{no}:
  there are two totally terminating term rewriting systems, one of them with uncountably many rules,
  whose disjoint union is not totally terminating.
  The proofs were found together with Claude (Anthropic). They are based on a few simple but insightful ideas and we hope that the reader enjoys them as much as we do.
  \keywords{term rewriting \and total termination \and modularity \and ordinals}
\end{abstract}

\section{Introduction}

The classical way to prove termination of a term rewriting system
is to interpret the function symbols by strictly monotone functions over a well-founded domain,
in such a way that each rule decreases for all values of its variables.
For instance, the function $\fun{f}(x, y) = 2x + y$ on the positive natural numbers proves termination
of the rewrite rule $\fun{f}(\fun{f}(x, y), z) \to \fun{f}(x, \fun{f}(y, z))$, since $4x + 2y + z > 2x + 2y + z$ for instantiations of $x, y, z$ as positive natural numbers~\cite{zantema1994}.
For arbitrary well-founded partial orders, this is a complete method~\cite{zantema1993,zantema1994} for proving termination.

Most classical techniques use a \emph{totally} ordered domain:
the natural numbers for polynomial interpretations~\cite{lankford1979,bencherifalescanne1987},
or ground terms ordered by the recursive path order~\cite{dershowitz1982}
over a total precedence on the set of function symbols.
(Under additional restrictions also the Knuth--Bendix order~\cite{knuthbendix1970} is total on ground terms.)
Ferreira and Zantema~\cite{ferreirazantema1993,ferreirazantema1996} call a system \emph{totally terminating}
if its termination can be shown by an interpretation in a total well-founded order,
and showed that all these techniques prove total termination.
Some techniques use orders that are not total.
For instance, matrix interpretations~\cite{hofbauerwaldmann2006,endrulliswaldmannzantema2008}
interpret terms as vectors of natural numbers,
where a decrease means a strict decrease in the first component and a weak decrease in all others; here for example the vectors $(0,1)$ and $(1,0)$ are incomparable.

A property is \emph{modular} if it carries over from two systems over disjoint signatures to their union.
Modular properties can be established in a divide-and-conquer manner:
it suffices to establish them for the smaller parts that a system is composed of.
For instance, confluence is modular~\cite{toyama1987jacm}.
Termination is not modular~\cite{toyama1987}, while simple termination is~\cite{kuriharaohuchi1990}.

Ferreira and Zantema~\cite{ferreirazantema1993,ferreirazantema1996} asked whether total termination is modular.
They proved it
when one of the two systems has no duplicating rules~\cite[Thm.~36]{ferreirazantema1996}.
The general case remained open~\cite[p.~111]{ferreira1995},
and is Problem~\#86 of the RTA List of Open Problems~\cite{rtaloop}.
The difficulty is that the two termination proofs may live in different orders.
If both live in the same well-order, they can simply be combined.
Ferreira and Zantema gave constructions that move a proof from an ordinal $\alpha$ to other ordinals,
but each keeps a trace of $\alpha$;
proofs in $\omega^2$ and in $\omega^{\omega}$, for instance,
could not be brought together~\cite[p.~111]{ferreira1995}.

In Section~\ref{sec:dependent}, we show that total termination is modular for systems with countably many rules.
The result is obtained by a simple twist on the lexicographic product construction
of Ferreira and Zantema~\cite[Thm.~33]{ferreirazantema1996},
which turns a proof in a domain $A$ into a proof in the lexicographic product $A \times \omega^{\gamma}$.
The only thing we change is to take a \emph{dependent} product instead:
the domain consists of pairs $(a,b)$ with $a \in A$ and $b$ ranging over $\omega^{\mu(a)}$. So the second component of the pair depends on the first component.
This absorbs the order type of $A$, so that any two such systems end up with proofs in a common ordinal.
This construction overcomes the problem observed in~\cite{ferreirazantema1996}: the non-dependent lexicographic product cannot absorb the dominant order type of $A$.

In Section~\ref{sec:constants} we extend the result to systems with arbitrarily many constants,
and hence possibly uncountably many rules,
provided that only finitely many non-constant function symbols occur in their rules;
such a system can even be combined with any totally terminating system.

In Section~\ref{sec:nonmodular} we show that these hypotheses cannot be dropped:
there are totally terminating systems $R_1$ with countably many rules and $R_2$ with $\aleph_1$ many rewrite rules
whose disjoint union is not totally terminating.
In every algebra for $R_1$ the countably many constants form a cofinal set,
whereas in every algebra for $R_2$ no countable subset is cofinal.

\section{Preliminaries on Ordinals}\label{sec:prelim}

In this section we collect the facts about ordinal arithmetic that we use in this paper;
see for instance~\cite{jech2003}.

Ordinals measure the length of well-orders.
We use von Neumann ordinals: every ordinal is the set of all smaller ordinals,
so $0 = \emptyset$, $1 = \{0\}$, $2 = \{0, 1\}$, and so on,
and $\omega = \{0, 1, 2, \dots\}$ is the first infinite ordinal.
The set of all countable ordinals is the first uncountable ordinal, $\omega_1$.
A total well-founded order is a \emph{well-order};
its \emph{order type} is the unique ordinal isomorphic to it.
Ordinals are ordered by $\alpha < \beta$ iff $\alpha \in \beta$.
Every set $S$ of ordinals has a \emph{supremum} $\sup S$,
the least ordinal $\ge$ all elements of $S$; it is the union $\bigcup S$.
The \emph{successor} of $\alpha$ is $\alpha + 1 = \alpha \cup \{\alpha\}$,
and an ordinal is a \emph{limit} if it is neither $0$ nor a successor;
a limit $\alpha$ is the supremum of the ordinals below it.

Arithmetic on ordinals is arithmetic on order types.
The sum $\alpha + \beta$ is the order type of $\alpha$ followed by $\beta$,
and the product $\alpha \cdot \beta$ is the order type of $\beta$ copies of $\alpha$, placed one after another.
For instance, $\omega + 1$ is $\omega$ followed by one more element, and it is larger than $\omega$,
while $1 + \omega = \omega$: a smaller element placed in front of $\omega$ disappears (see Lemma~\ref{lem:powers}).
For a well-ordered set $I$ and ordinals $\beta_i$ with $i \in I$,
the \emph{ordered sum} $\sum_{i \in I} \beta_i$ is the order type of the $\beta_i$ placed one after another
in the order of $I$, that is, of
$\{(i, y) \mid i \in I,\ y < \beta_i\}$ ordered lexicographically (comparison from left to right).
Powers are given by $\omega^0 = 1$, $\omega^{a+1} = \omega^a \cdot \omega$,
and $\omega^a = \sup_{b < a} \omega^b$ for limits $a$.
An ordinal $M$ is \emph{additively principal} if $x, y < M$ implies $x + y < M$,
that is, $M$ cannot be reached by adding two smaller ordinals.
A limit $M$ has \emph{cofinality~$\omega$}, written $\mathrm{cf}(M) = \omega$,
if $M = \sup_{k \in \nat} c_k$ for some ordinals $c_0 < c_1 < c_2 < \cdots$.
More generally, the \emph{cofinality} $\mathrm{cf}(M)$ of a limit $M$ is the least ordinal $\kappa$
such that $M = \sup_{\xi < \kappa} c_{\xi}$ for some ordinals $c_{\xi} < M$ with $c_{\xi} < c_{\eta}$ whenever $\xi < \eta < \kappa$;
it is a \emph{regular cardinal}~\cite{jech2003}, that is, an infinite cardinal $\kappa$ with $\mathrm{cf}(\kappa) = \kappa$.
A subset $S$ of a well-order $(A, >)$ is \emph{cofinal} if for every $a \in A$ there is an $s \in S$ with $a \le s$.
The additively principal ordinals $M \ge 2$ are exactly the powers $\omega^{\theta}$ with $\theta \ge 1$~\cite{jech2003}.
Hence an ordinal $M \ge 2$ is additively principal of cofinality~$\omega$
if and only if $M = \omega^{\theta}$ for some $\theta \ge 1$ with $\mathrm{cf}(M) = \omega$.
This holds, for instance, if $\theta$ is a successor $\theta' + 1$,
since then $\omega^{\theta} = \omega^{\theta'} \cdot \omega = \sup_{n \in \nat} \omega^{\theta'} \cdot n$.

Besides the usual laws of ordinal arithmetic, such as
$\alpha \cdot (\beta + \gamma) = \alpha \cdot \beta + \alpha \cdot \gamma$ and $\omega^a \cdot \omega^b = \omega^{a+b}$,
and the fact that a sum indexed by $\omega$ is the supremum of its partial sums,
we use the following facts.

\begin{lemma}[\cite{jech2003}]\label{lem:powers}
  We have the following facts about powers of $\omega$:
  \begin{enumerate}[label=(\roman*), ref=\thelemma(\roman*)]
    \item\label{ord:expmono}
      $a \mapsto \omega^a$ is strictly increasing and continuous,
      that is, $\omega^{\sup S} = \sup_{a \in S} \omega^a$ for every non-empty set $S$ of ordinals;
      moreover, $a \le \omega^a$ for every $a$.
    \item\label{ord:principal}
      Every power $\omega^m$ is additively principal.
    \item\label{ord:absorb}
      \emph{Absorption:} if $x < \omega^m$, then $x + \omega^m = \omega^m$. \qed
  \end{enumerate}
\end{lemma}

\paragraph{The natural sum.}
Ordinal addition is not commutative, and it is not strictly increasing in its left argument:
$0 + \omega = \omega = 1 + \omega$.
The reason is that the lower terms of the left argument are absorbed by the leading term of the right one.
Ordinals can be written as polynomials in $\omega$ with natural numbers as coefficients:
for ordinals $x$ and $y$ there are exponents $e_1 > \dots > e_k$
and natural numbers $c_1, \dots, c_k, d_1, \dots, d_k$, possibly $0$, such that
\begin{align*}
  x = \omega^{e_1}c_1 + \cdots + \omega^{e_k}c_k
  \quad\text{and}\quad
  y = \omega^{e_1}d_1 + \cdots + \omega^{e_k}d_k .
\end{align*}
If zero coefficients are not allowed,
the representation of an ordinal is unique and known as its \emph{Cantor normal form}.
Hessenberg's \emph{natural sum}~\cite{hessenberg1906} adds these polynomials coefficient by coefficient:
\begin{align*}
  x \natsum y = \omega^{e_1}(c_1 + d_1) + \cdots + \omega^{e_k}(c_k + d_k) .
\end{align*}
For instance, $1 \natsum \omega = \omega \natsum 1 = \omega + 1$,
and $(\omega^2 + \omega) \natsum (\omega^2 \cdot 3 + 1) = \omega^2 \cdot 4 + \omega + 1$,
whereas the ordinary sum is $(\omega^2 + \omega) + (\omega^2 \cdot 3 + 1) = \omega^2 \cdot 4 + 1$.

\begin{lemma}[\cite{hessenberg1906}]\label{lem:nsum}
  We have the following facts about natural sums:
  \begin{enumerate}[label=(\roman*), ref=\thelemma(\roman*)]
    \item\label{ord:nsum}
      The natural sum is commutative, associative, and strictly increasing in each argument.
    \item\label{ord:nsumclosed}
      If $x, y < \omega^{\nu}$, then $x \natsum y < \omega^{\nu}$. \qed
  \end{enumerate}
\end{lemma}

\section{Total Termination}

We assume familiarity with term rewriting~\cite{terese2003,baadernipkow1998}.
We write $\terms{\signature}{\vars}$ for the terms over a signature $\signature$ and a countably infinite set of variables $\vars$,
and $\redr{R}$ for the rewrite relation of a TRS $R$.
For TRSs $R_1$, $R_2$ over disjoint signatures $\signature_1$, $\signature_2$,
the \emph{disjoint union} $R_1 \disjointunion R_2$ is $R_1 \cup R_2$ over $\signature_1 \cup \signature_2$.
An order is a strict partial order;
it is \emph{well-founded} if every non-empty subset has a minimal element.

\begin{definition}[\cite{zantema1993,zantema1994}]\label{def:algebra}
  A \emph{well-founded monotone $\signature$-algebra} $(A, >)$ is a non-empty set $A$
  with a well-founded order $>$ and,
  for every $f \in \signature$ of arity $n$, a function $\funinterp[A]{f} \colon A^n \to A$
  that is \emph{strictly monotone} in each argument:
  \begin{align*}
    a_i > b \implies \funinterp[A]{f}(a_1, \dots, a_i, \dots, a_n) > \funinterp[A]{f}(a_1, \dots, b, \dots, a_n) \;.
  \end{align*}
  For an assignment $\sigma \colon \vars \to A$,
  the \emph{interpretation} of terms is given by
  \begin{align*}
    \interp[A]{x}{\sigma} &= \sigma(x) &
    \interp[A]{f(t_1, \dots, t_n)}{\sigma} &= \funinterp[A]{f}(\interp[A]{t_1}{\sigma}, \dots, \interp[A]{t_n}{\sigma}) \;.
  \end{align*}
  We write $s \gtalgebra{A} t$ if $\interp[A]{s}{\sigma} > \interp[A]{t}{\sigma}$ for all $\sigma$.
\end{definition}

If $R \subseteq {\gtalgebra{A}}$, then $s \redr{R} t$ implies $s \gtalgebra{A} t$ by strict monotonicity,
so $R$ is terminating:
the values of an infinite rewrite sequence would form a set without a minimal element.

\begin{definition}[\cite{ferreirazantema1993,ferreirazantema1996}]\label{def:tt}
  A TRS $R$ over $\signature$ is \emph{totally terminating}
  if $R \subseteq {\gtalgebra{A}}$ for a well-founded monotone $\signature$-algebra $(A, >)$ whose order $>$ is total.
  We then say that $R$ is \emph{totally terminating in} $(A, >)$.
  Following~\cite[Def.~32]{ferreirazantema1996}, $\ordertypes{R}$ denotes the class of order types of such algebras.
\end{definition}

By transporting the functions along the isomorphism between a total well-founded order and its order type,
one can assume without loss of generality that interpretations are over ordinals.
We need the following facts from the literature.

\begin{lemma}\label{lem:facts}
  We collect some facts about total termination
  from~\cite{ferreirazantema1996}:
  \begin{enumerate}[label=(\roman*), ref=\thelemma(\roman*)]
    \item\label{lem:same}
      If $\signature_1 \cap \signature_2 = \emptyset$,
      then $\ordertypes{R_1 \disjointunion R_2} = \ordertypes{R_1} \cap \ordertypes{R_2}$~\cite[p.~151]{ferreirazantema1996}.
    \item\label{lem:countable}
      If $\signature$ is countable and $R$ is totally terminating,
      then $\ordertypes{R}$ contains a countable ordinal~\cite[Thm.~13]{ferreirazantema1996}.
    \item\label{lem:infl}
      In a total well-founded monotone algebra $(A, >)$,
      $\funinterp[A]{f}(a_1, \dots, a_n) \ge a_i$ for every $i$~\cite[Lemma~14]{ferreirazantema1996}. \qed
  \end{enumerate}
\end{lemma}

\noindent
By Lemma~\ref{lem:same}, everything comes down to changing the order type of an algebra.

Ferreira and Zantema~\cite[Lemma~12]{ferreirazantema1996} show that
adding a new constant to the signature does not affect total termination.
The same holds for arbitrary new function symbols:
total termination does not depend on function symbols that do not occur in the rules.

\begin{lemma}\label{lem:unused}
  Let $R$ be a TRS over $\signature$, and let $\signature' \supseteq \signature$.
  Then $R$ is totally terminating over $\signature$ if and only if it is totally terminating over $\signature'$.
  In particular, if $R$ has countably many rules,
  then $R$ is totally terminating if and only if it is totally terminating
  over the set of function symbols occurring in its rules, which is countable.
\end{lemma}

\begin{proof}
  For the `if' part, forget the symbols in $\signature' \setminus \signature$.
  For the `only if' part, we extend the argument of~\cite[Lemma~12]{ferreirazantema1996} for constants.
  Let $R$ be totally terminating in $(A, >)$ over $\signature$.
  By~\cite[Thm.~35]{ferreirazantema1996}, $R$ is also totally terminating
  in an algebra whose elements are the non-empty finite multisets over $A$,
  ordered by the multiset extension of $>$.
  There, interpret every constant in $\signature' \setminus \signature$ by a fixed element,
  and every other symbol in $\signature' \setminus \signature$ by the multiset union of its arguments,
  which is strictly monotone in each argument.
  The rules contain no symbols of $\signature' \setminus \signature$, so they still decrease.
  For the second statement, note that every rule contains finitely many symbols. \qed
\end{proof}

The restriction to countably many rules in Theorem~\ref{thm:main} covers in particular all TRSs over countable signatures:

\begin{lemma}\label{lem:countrules}
  Every TRS over a countable signature has countably many rules.
\end{lemma}

\begin{proof}
  If $\signature$ is countable, then so is $\terms{\signature}{\vars}$,
  since $\vars$ is countable and every term is a finite string over $\signature \cup \vars$.
  Hence a TRS over $\signature$, being a subset of $\terms{\signature}{\vars} \times \terms{\signature}{\vars}$,
  is countable. \qed
\end{proof}

\section{Modularity for Countable Systems}\label{sec:dependent}

In this section we show that total termination is modular for TRSs with countably many rules.
It suffices to show that two totally terminating TRSs $R_1$ and~$R_2$ over disjoint signatures
are totally terminating in algebras of the same order type (see Lemma~\ref{lem:same}).

By Lemmas~\ref{lem:unused} and~\ref{lem:countable},
we may start from algebras $A_1$ and~$A_2$ of countable order types $\alpha_1$ and $\alpha_2$.
We show that both can be turned into algebras of order type $\omega^M$,
where $M = \omega^{\nu+1}$ for an arbitrary $\nu \ge \alpha_1, \alpha_2$, in two steps:
\begin{enumerate}[label=(\roman*), ref=\thelemma(\roman*)]
  \item
    First, we generalize the lexicographic product construction of Ferreira and Zantema to a dependent product,
    in which the range of the second component depends on the first (Lemma~\ref{lem:pairs}).
  \item
    Second, we choose these ranges such that they absorb the order type of the original algebra,
    and the dependent product has order type $\omega^M$ (Lemma~\ref{lem:abs}).
\end{enumerate}

We start with the construction of Ferreira and Zantema~\cite[Thm.~33]{ferreirazantema1996}:
a TRS that is totally terminating in $(A, >)$ is also totally terminating in the product $A \times \omega^{\gamma}$,
ordered lexicographically (comparison from left to right):
\begin{align*}
  (a, y) \gtlex (a', y') \quad\iff\quad a > a' \vee (a = a' \wedge y > y') \;.
\end{align*}
The interpretation of every function symbol $f$ is extended from $A$ to $A \times \omega^{\gamma}$
by applying $\funinterp[A]{f}$ to the first components and the natural sum to the second components:
\begin{align*}
  \funinterp[A \times \omega^{\gamma}]{f}\big((a_1, y_1), \dots, (a_n, y_n)\big)
  = \big(\funinterp[A]{f}(a_1, \dots, a_n),\ y_1 \natsum \cdots \natsum y_n\big) .
\end{align*}
The first component carries the termination proof; the second only ensures strict monotonicity.
We replace the product by a dependent product,
in which the range of the second component depends on the first.

\begin{lemma}[Dependent version of {\cite[Thm.~33]{ferreirazantema1996}}]\label{lem:pairs}
  Let $R$ be totally terminating in $(A, >)$,
  and let $\mu$ be a map from $A$ to the ordinals with $\mu(a) \le \mu(a')$ whenever $a \le a'$.
  Let
  \begin{align*}
    \dependentproduct{A}{\mu} = \{(a, y) \mid a \in A,\ y < \omega^{\mu(a)}\}
  \end{align*}
  and interpret every function symbol $f$ of arity $n$ on $\dependentproduct{A}{\mu}$ by
  \begin{align*}
    \funinterp{f}\big((a_1, y_1), \dots, (a_n, y_n)\big) = \big(\funinterp[A]{f}(a_1, \dots, a_n),\ y_1 \natsum \cdots \natsum y_n\big)
  \end{align*}
  for all $(a_1, y_1), \dots, (a_n, y_n) \in \dependentproduct{A}{\mu}$;
  here a constant $c$ is interpreted as $(\funinterp[A]{c}, 0)$.
  Then $R$ is totally terminating in $(\dependentproduct{A}{\mu}, \gtlex)$.
\end{lemma}

\begin{proof}
  We start by showing that $\funinterp{f}$ is well-defined.
  Let $(a_1, y_1), \dots, (a_n, y_n) \in \dependentproduct{A}{\mu}$ and $t = \funinterp[A]{f}(a_1, \dots, a_n)$.
  By Lemma~\ref{lem:infl}, $a_i \le t$, so $y_i < \omega^{\mu(a_i)} \le \omega^{\mu(t)}$ by Lemma~\ref{ord:expmono}.
  Hence $y_1 \natsum \cdots \natsum y_n < \omega^{\mu(t)}$ by Lemma~\ref{ord:nsumclosed}.

  The rest of the proof is the same as that of~\cite[Thm.~33]{ferreirazantema1996}.
  The lexicographic order is total and well-founded.
  The functions $\funinterp{f}$ are strictly monotone:
  if the first component of an argument increases, so does the first component of the result;
  if only the second component increases, the first component of the result is unchanged
  and the natural sum increases by Lemma~\ref{ord:nsum}.
  Finally, every rule decreases,
  since it decreases on the first components of the pairs, for all interpretations of the variables. \qed
\end{proof}

\paragraph{The order type of $\dependentproduct{A}{\mu}$.}
The algebra $\dependentproduct{A}{\mu}$ consists of copies of the ordinals $\omega^{\mu(a)}$ placed one after another in the order of $A$,
so its order type is the ordered sum $\sum_{a\in A}\omega^{\mu(a)}$.
For constant $\mu \equiv \gamma$ this is $\omega^{\gamma} \cdot \alpha$,
where $\alpha$ is the order type of $A$, and $\alpha$ remains visible as the last factor.
If $\mu$ grows fast enough, however, each $\omega^{\mu(a)}$ absorbs everything before it (Lemma~\ref{ord:absorb}).

\begin{example}\label{ex:two}
  Lemma~\ref{lem:pairs} enables the following domain extensions:
  \begin{itemize}
    \item \emph{From $\nat$ to $\omega^{\omega}$.}
      Take $A = \nat$ and $\mu(n) = n$.
      Then $\dependentproduct{\nat}{\mu}$ has order type $1 + \omega + \omega^2 + \cdots$,
      whose partial sums are $1$, $\omega$, $\omega^2$, and so on, by Lemma~\ref{ord:absorb}.
      So the total, the supremum of these partial sums, is $\omega^{\omega}$ by Lemma~\ref{ord:expmono}.
    \item \emph{From $\omega^2$ to $\omega^{\omega}$.}
      Take $A = \omega^2 = \{\omega a + b \mid a, b \in \nat\}$ and $\mu(\omega a + b) = 2a$.
      For each $a$, the $\omega$ elements $\omega a + b$ each contribute $\omega^{2a}$,
      together $\omega^{2a} \cdot \omega = \omega^{2a+1}$.
      The total is $\omega + \omega^3 + \omega^5 + \cdots = \omega^{\omega}$,
      again by Lemma~\ref{ord:absorb} and~\ref{ord:expmono}.
  \end{itemize}
  Thus systems totally terminating in $\nat$, $\omega^2$ or $\omega^{\omega}$
  are all totally terminating in~$\omega^{\omega}$.
  In particular, proofs in $\omega^2$ and in $\omega^{\omega}$,
  which the constructions of Ferreira and Zantema could not bring to a common ordinal~\cite[p.~153]{ferreirazantema1996},
  now meet in $\omega^{\omega}$.
\end{example}

We now establish the absorption seen in Example~\ref{ex:two} in general:
for every order type $\alpha$ that is a successor or has cofinality~$\omega$,
the ranges $\omega^{\mu(a)}$ can be chosen such that the dependent product has order type $\omega^M$,
for every sufficiently large $M$ of a suitable form.

\begin{lemma}[Absorption]\label{lem:abs}
  Let $\alpha$ be an ordinal that is a successor or has cofinality~$\omega$,
  and let $M > \alpha$ be additively principal of cofinality~$\omega$.
  Then there is a non-decreasing $\mu$ on $\alpha$ with $\sum_{a<\alpha}\omega^{\mu(a)} = \omega^M$.
\end{lemma}

\begin{proof}
  If $\alpha = \alpha' + 1$, let $\mu$ be $0$ below $\alpha'$ and $\mu(\alpha') = M$.
  The sum is $\alpha' + \omega^M$, which equals $\omega^M$ by Lemma~\ref{ord:absorb},
  since $\alpha' < M \le \omega^M$ by Lemma~\ref{ord:expmono}.

  Otherwise $\alpha$ has cofinality~$\omega$,
  so there are ordinals $0 = a_0 < a_1 < a_2 < \cdots$ with $\alpha = \sup_{k \in \nat} a_k$.
  These points cut $\alpha$ into consecutive blocks $B_k = [a_k, a_{k+1})$,
  of order types $\beta_k$ with $1 \le \beta_k \le \alpha < M$.
  Let $c_0 < c_1 < c_2 < \cdots$ be ordinals with $M = \sup_{k \in \nat} c_k$.
  Let $\mu = c_k$ on $B_k$; this is non-decreasing.
  Block $B_k$ contributes $\omega^{c_k} \cdot \beta_k$,
  so the sum is the supremum of the partial sums $S_K$ for $K \in \nat$, defined by
  \begin{align*}
    S_K = \omega^{c_0} \cdot \beta_0 + \cdots + \omega^{c_K} \cdot \beta_K \;.
  \end{align*}
  Since $c_k < M$ and $\beta_k < M$, and $M$ is additively principal, we have $c_k + \beta_k < M$.
  Hence $\omega^{c_k} \cdot \beta_k \le \omega^{c_k} \cdot \omega^{\beta_k} = \omega^{c_k + \beta_k} < \omega^M$
  by Lemma~\ref{ord:expmono},
  and $S_K < \omega^M$ by Lemma~\ref{ord:principal}.
  On the other hand, $S_K \ge \omega^{c_K}$, and
  $\sup_{K \in \nat} \omega^{c_K} = \omega^{\sup_{K \in \nat} c_K} = \omega^M$ by Lemma~\ref{ord:expmono}.
  So the sum is $\omega^M$. \qed
\end{proof}

\begin{theorem}\label{thm:main}
  Let $R_1$ and $R_2$ be totally terminating TRSs with countably many rules,
  over disjoint signatures $\signature_1$ and $\signature_2$.
  Then $R_1 \disjointunion R_2$ is totally terminating.
\end{theorem}

\begin{proof}
  Let $\signature_i' \subseteq \signature_i$ be the set of symbols occurring in the rules of $R_i$.
  By Lemma~\ref{lem:unused}, $\signature_i'$ is countable
  and $R_i$ is totally terminating over $\signature_i'$.
  By Lemma~\ref{lem:countable}, $R_i$ is totally terminating in an algebra $A_i$ over $\signature_i'$
  of some countable order type $\alpha_i$;
  being countable, $\alpha_i$ is a successor or has cofinality~$\omega$.
  Choose an ordinal $\nu \ge \alpha_1, \alpha_2$ and put $M = \omega^{\nu+1}$.
  It satisfies the conditions of Lemma~\ref{lem:abs}:
  \begin{itemize}
    \item $M$ is additively principal of cofinality~$\omega$,
      since it is a power of $\omega$ with a successor exponent;
    \item $M > \nu \ge \alpha_i$, because $\nu \le \omega^{\nu} < \omega^{\nu+1}$ by Lemma~\ref{ord:expmono}.
  \end{itemize}
  Lemma~\ref{lem:abs} gives $\mu_i$,
  and Lemma~\ref{lem:pairs} then shows that $R_i$ is totally terminating in $\dependentproduct{A_i}{\mu_i}$, which has order type $\omega^M$.
  So $\omega^M \in \ordertypes{R_1} \cap \ordertypes{R_2}$ over $\signature_1'$ and $\signature_2'$,
  and $R_1 \disjointunion R_2$ is totally terminating over $\signature_1' \cup \signature_2'$ by Lemma~\ref{lem:same}.
  By Lemma~\ref{lem:unused}, it is also totally terminating over $\signature_1 \cup \signature_2$. \qed
\end{proof}

The same choice of $M$ works for countably many pairwise disjoint systems at once.
Countability is used only to obtain algebras whose order type is a successor or has cofinality~$\omega$.

More generally,
$R_1 \disjointunion R_2$ is totally terminating
whenever $R_1$ and $R_2$ are totally terminating in algebras
whose order types are successors or have cofinality~$\kappa$, for a common~$\kappa$.\footnote{
  The proof of Lemma~\ref{lem:abs} generalizes to cofinal sequences of any length~$\kappa$
  instead of sequences indexed by~$\nat$.
}

\section{Modularity with Uncountable Constants}\label{sec:constants}

Beyond countable systems,
a practically interesting case is that of systems with uncountably many constants,
for instance a constant for every real or complex number,
and finitely many function symbols for operations on them.
We now show that such systems have algebras of every regular cofinality~$\kappa$,
and hence can be combined with every totally terminating system.
The proof combines the compactness theorem of first-order logic
with the argument of Dershowitz~\cite{dershowitz1982} that simplification orders over finite signatures are well-founded.

\begin{lemma}\label{lem:cofomega}
  Let $R$ be a totally terminating TRS over a signature $\signature$
  with finitely many non-constant function symbols, and let $\kappa$ be a regular cardinal.
  Then $R$ is totally terminating in an algebra whose order type is a successor or has cofinality~$\kappa$.
\end{lemma}

\begin{proof}
  Let $R$ be totally terminating in $(A, >)$.
  If $A$ has a maximum, its order type is a successor,
  so assume that $A$ has no maximum.

  \emph{Step 1: Construction of $M$.}
  Since the constants may be cofinal in $(A, >)$,
  we use the compactness theorem to construct a structure $M$ with elements $e_{\xi}$ for $\xi < \kappa$,
  each above the values of all ground terms built from the constants and the $e_{\zeta}$ with $\zeta < \xi$,
  that has all properties of an algebra for $R$, except possibly well-foundedness.
  Let $E = \{e_{\xi} \mid \xi < \kappa\}$ be a set of fresh constants,
  and let $T$ be the first-order theory over the relation symbol $<$ and the function symbols in $\signature \cup E$
  that consists of the following sentences:
  \begin{enumerate}[label=(\alph*), ref=(\alph*)]
    \item\label{T:order}
      $<$ is a strict total order;
    \item\label{T:mono}
      every $f \in \signature$ is strictly monotone and satisfies $x_i \le f(x_1, \dots, x_n)$;
    \item\label{T:rules}
      $r < \ell$ for all values of the variables, for every rule $\ell \to r$ in~$R$;
    \item\label{T:less}
      $c < d$ for all constants $c, d \in \signature$ with $\funinterp[A]{c} < \funinterp[A]{d}$;
    \item\label{T:eq}
      $c = d$ for all constants $c, d \in \signature$ with $\funinterp[A]{c} = \funinterp[A]{d}$;
    \item\label{T:new}
      $t < e_{\eta}$ for all $\eta < \kappa$ and all ground terms $t$ over $\signature \cup \{e_{\xi} \mid \xi < \eta\}$.
  \end{enumerate}
  The sentences~\ref{T:mono} hold in $A$ by Lemma~\ref{lem:infl}.
  Every finite subset of $T$ is satisfied by $A$
  if the finitely many $e_{\eta}$ occurring in it are interpreted one after another, in increasing order of~$\eta$,
  by elements larger than the values of the finitely many terms $t$ in its sentences~\ref{T:new};
  this is possible since $A$ has no maximum.
  By the compactness theorem~\cite{changkeisler1990}, $T$ has a model $M$.
  Let $B$ be the set of values $\funinterp[M]{t}$ in $M$ of the ground terms $t$ over $\signature \cup E$.
  It contains the values of all constants and is closed under the functions $\funinterp[M]{f}$.
  Since all sentences of $T$ are universal, $B$ is a model of $T$ as well.
  A ground term over $\signature \cup E$ contains only finitely many $e_{\xi}$,
  and since $\kappa$ is a limit, its value is below some $\funinterp[M]{e_{\eta}}$ by~\ref{T:new}.
  Moreover, $\funinterp[M]{e_{\xi}} < \funinterp[M]{e_{\eta}}$ for $\xi < \eta < \kappa$ by~\ref{T:new}.
  Hence, once we know that $B$ is well-founded,
  $R$ is totally terminating in $B$,
  and the order type of $B$ has cofinality~$\mathrm{cf}(\kappa) = \kappa$,
  as witnessed by the cofinal sequence of the $\funinterp[M]{e_{\xi}}$ for $\xi < \kappa$.

  \emph{Step 2: $B$ is well-founded.}
  We adapt the argument of Dershowitz~\cite{dershowitz1982}, which is based on Kruskal's tree theorem.
  The values of the constants in $\signature$ are ordered as in $A$ by~\ref{T:less} and~\ref{T:eq},
  and the values of the $e_{\xi}$ lie above all of them and increase with~$\xi$ by~\ref{T:new}.
  So the values of all constants form a well-founded total order.
  For ground terms $s$ and $t$, we write $s \trianglelefteq t$ if $s$ can be obtained from $t$
  by repeatedly replacing a subterm $f(t_1, \dots, t_n)$ by one of its arguments~$t_i$,
  or a constant $d$ by a constant $c$ with $\funinterp[M]{c} \le \funinterp[M]{d}$.
  This is the homeomorphic embedding~\cite{dershowitz1982},
  extended by the replacement of constants by smaller ones.
  By $x_i \le f(x_1, \dots, x_n)$ and monotonicity, no replacement increases the value in $M$,
  so $s \trianglelefteq t$ implies $\funinterp[M]{s} \le \funinterp[M]{t}$.
  Since there are finitely many non-constant function symbols,
  and the constants are well-quasi-ordered by their values,
  Kruskal's tree theorem~\cite{kruskal1960} yields $t_i \trianglelefteq t_j$ for some $i < j$
  in every infinite sequence $t_0, t_1, \dots$ of ground terms.
  Hence there is no infinite sequence with $\funinterp[M]{t_0} > \funinterp[M]{t_1} > \cdots$,
  that is, $B$ is well-founded. \qed
\end{proof}

\begin{theorem}\label{thm:constants}
  Let $R_1$ and $R_2$ be totally terminating TRSs over disjoint signatures $\signature_1$ and $\signature_2$,
  such that only finitely many non-constant function symbols occur in the rules of~$R_1$.
  Then $R_1 \disjointunion R_2$ is totally terminating.\footnote{
    Lemma~\ref{lem:cofomega}, and hence Theorem~\ref{thm:constants}, depends on the axiom of choice:
    the compactness theorem for uncountable languages requires the ultrafilter lemma,
    and the proof of Kruskal's tree theorem uses dependent choice,
    as does the step from the absence of infinite descending sequences to well-foundedness.
    The results of Sections~\ref{sec:prelim}--\ref{sec:dependent},
    in particular Theorem~\ref{thm:main}, do not use the axiom of choice.
  }
\end{theorem}

\begin{proof}
  Let $\signature_i' \subseteq \signature_i$ be the set of symbols occurring in the rules of $R_i$.
  By Lemma~\ref{lem:unused}, $R_i$ is totally terminating over $\signature_i'$.
  Let $R_2$ be totally terminating in an algebra $A_2$ over $\signature_2'$,
  and let $\kappa = \mathrm{cf}(\alpha_2)$ if its order type $\alpha_2$ is a limit, and $\kappa = \omega$ otherwise.
  By Lemma~\ref{lem:cofomega}, $R_1$ is totally terminating in an algebra $A_1$ over $\signature_1'$
  whose order type is a successor or has cofinality~$\kappa$.
  By the remark at the end of Section~\ref{sec:dependent},
  $R_1 \disjointunion R_2$ is totally terminating over $\signature_1' \cup \signature_2'$,
  and hence over $\signature_1 \cup \signature_2$ by Lemma~\ref{lem:unused}. \qed
\end{proof}

\section{Non-Modularity in General}\label{sec:nonmodular}

The first modularity result, Theorem~\ref{thm:main} states that total termination is modular for TRSs that have at most countably infinitely many rewrite rules. A natural question is whether modularity still holds if one of the two TRSs has $\aleph_1$ many rewrite rules.
The second modularity result, Theorem~\ref{thm:constants} is concerned with the disjoint sum of two TRSs that may have uncountably many rewrite rules, but requires one of them to use only finitely many constants in their rewrite rules. A natural question is then whether we can extend this to allowing countably infinitely many constants in both TRSs.

In this section we present two TRSs, found in interaction with Claude. We show that they are both totally terminating. However, their disjoint union is not totally terminating.
The first TRS has countably infinitely many rewrite rules, but the second TRS has $\aleph_1$ many rewrite rules.
The example hence shows that the requirement of Theorem~\ref{thm:main} cannot be weakened.
Also, the first TRS uses countably infinitely many constants.
The example hence shows that the requirement of Theorem~\ref{thm:constants} cannot be weakened.

\subsection{The Countable System \texorpdfstring{$R_1$}{R1}}

We start by presenting the TRS $R_1$.
It uses as signature $\signature_1$ consisting of countably infinitely many constants, and countably infinitely many binary function symbols:

\begin{center}
\begin{tabular}{rccl}
  constants: &  $\fun{c}_n$ && for  $n < \omega$\\
  binary function symbols: & $\fun{f}_n$ && for  $n < \omega$
\end{tabular}
\end{center}

\noindent
There are countably infinitely many duplicating rewrite rules:
  \begin{align*}
    \fun{f}_n(x, \fun{c}_n) & \to \fun{f}_{n+1}(x, x)
      \tag{$\mathrm{F}_n$}\label{rule:F}
  \end{align*}
for $n < \omega$.
An example of a rewrite sequence in $R_1$ ending in normal form:
\[
\fun{f}_7 (\fun{c}_8 , \fun{c}_7 ) \to
\fun{f}_8 (\fun{c}_8 , \fun{c}_8 ) \to
\fun{f}_9 ( \fun{c}_8 , \fun{c}_8)
\]

\noindent
First we show that if $R_1$ is totally terminating, then we can use its countably infinitely many constant symbols to build a cofinal set.

\begin{lemma}\label{lem:cofinal}
  Let $(A, >)$ be a total well-founded monotone $\signature_1$-algebra.
  Suppose that $R_1 \subseteq {>}$.
  Then the set $\{ \, \funinterp{\fun{c}_n} \, \mid n \in \nat\}$ is cofinal in $(A, >)$.

\end{lemma}

\begin{proof}
We assume that $R_1 \mathord{\subseteq} >$
for a total well-founded $\signature_1$-algebra $(A , >)$.
We aim to show that $\{ \, \funinterp{\fun{c}_n} \, \mid n \in \nat\}$ is cofinal in $(A, >)$, that is:
for every $a \in A$ there is
$n \in \nat$ such that $a \le \funinterp{c_n}$.
Suppose this is not the case.
Then there is $a \in A$ such that for all $n \in \nat$ we have
$a > \funinterp{c_n}$.
Then, for any $n \in \nat$, we find, using that $>$ is total and monotonic, and that $R_1 \subseteq {>}$:
\[
    \funinterp{\fun{f}_n}(a, a) \ge
    \funinterp{\fun{f}_n}(a, \funinterp{\fun{c}_n}) > \funinterp{\fun{f}_{n+1}}(a, a)
\]
Using this, we can construct an infinite descending sequence:
\[
\funinterp{\fun{f}_0} (a,a) \ge
\funinterp{\fun{f}_0} (a, \funinterp{\fun{c}_0} >
\funinterp{\fun{f}_1} (a, a) \ge
\funinterp{\fun{f}_1} (a, \funinterp{\fun{c}_1} >
\funinterp{\fun{f}_2} (a,a) \ge
\ldots
\]
This contradicts the well-foundedness of $(A, >)$. \qed
\end{proof}
Second we show that $R_1$ is totally terminating, using the set of natural numbers with the standard ordering as carrier set.

\begin{lemma}\label{lem:modelcountable}
  $R_1$ is totally terminating in $\omega$.
\end{lemma}

\begin{proof}
We show that $(\omega, >)$ with interpretation
\begin{align*}
  \funinterp{\fun{c}_n} &= n \\
  \funinterp{\fun{f}_n}(a, b) &=  a + b + (\max(a + 1 - n, 0))^2
\end{align*}
is a total well-founded monotone $\signature_1$-algebra with $R_1 \subseteq {>}$.

The functions $\funinterp{\fun{f}_n}$ are strictly monotone in both arguments.
Let $n\in \nat$ arbitrary.
We write $l_n$ for the left-hand side of $F_n$,
and $r_n$ for its right-hand side.
We consider $F_n$ with an arbitrary
assignment $\sigma$.
Let $\sigma (x) = a$. We consider two cases.

If $a+1-n >0$, that is, $n \leq a$, then we have:
\begin{align*}
\funinterp{\fun{f}_n} (a, \funinterp{\fun{c}_n})
&=
a^2 +3a-2an-n+n^2 \\
\funinterp{\fun{f}_{n+1}} (a, a)
&=
a^2 +2a -2an+n^2
\end{align*}
We have
$\interp[\mbox{}]{l_n}{\sigma} - \interp[\mbox{}]{r_n}{\sigma} =
a-n+1 >0$.

If $a+1 -n \leq 0$, then we have
\begin{align*}
\funinterp{\fun{f}_n} (a, \funinterp{\fun{c}_n})
&=
a + n \\
\funinterp{\fun{f}_{n+1}} (a, a)
&=
a+a
\end{align*}
Here $\interp[\mbox{}]{l_n}{\sigma} - \interp[\mbox{}]{r_n}{\sigma} =
n-a>0$.
So
$\interp[\mbox{}]{l_n}{\sigma} > \interp[\mbox{}]{r_n}{\sigma}$
for any assignment $\sigma$.
\qed
\end{proof}

Considering the example rewrite sequence above, we indeed find a decrease:
\begin{align*}
  \moves{\fun{f}_7 (\fun{c}_8 , \fun{c}_7 )} =
  8+7+ (\max(8 + 1 - 7, 0))^2  = 19\\
  \moves{\fun{f}_8 (\fun{c}_8 , \fun{c}_8 )} =
  8+8 + (\max(8 + 1 - 8, 0))^2  = 17\\
  \moves{\fun{f}_9 ( \fun{c}_8 , \fun{c}_8)} =
  8+8+ (\max(8 + 1 - 9, 0))^2 = 16
\end{align*}

\subsection{The Uncountable System \texorpdfstring{$R_2$}{R2}}

Now we present a second TRS, $R_2$, that has uncountably many function symbols and uncountably many rewrite rules.
Its signature $\signature_2$ consists of the following function symbols:

\begin{center}
\begin{tabular}{rccl}
  constants: &  $\fun{d}_i$ && for  $i < \omega_1$\\
  binary function symbols: & $\fun{g}_n$ && for  $n < \omega$ \\
  ternary function symbols: &  $\fun{h}_{n, i, j}$ &&
  for $i, j < \omega_1$ and $n < \omega$
\end{tabular}
\end{center}

\noindent
The TRS $R_2$ has uncountably infinitely
many duplicating rewrite rules:
 \begin{align*}
    \fun{h}_{n,i,j}(\fun{d}_j, \fun{g}_n(x, \fun{d}_i), \fun{g}_n(x, \fun{d}_j))
      & \to \fun{h}_{n,i,j}(x, \fun{g}_{n+1}(x, \fun{d}_i), \fun{g}_{n+1}(x, \fun{d}_j))
      \tag{$\mathrm{H}_{n,i,j}$}\label{rule:H}
  \end{align*}
for $n < \omega$ and $i < j < \omega_1$.
An example of a rewriting sequence in $R_2$ ending in normal form:
\[
\fun{h}_{5,3,7} ( \fun{d}_7 ,
                  \fun{g}_5 (x, \fun{d}_3 ),
                  \fun{g}_5 (x, \fun{d}_7 ) )
\to
\fun{h}_{5,3,7} (x , \fun{g}_6 (x, \fun{d}_3) , \fun{g}_6 (x, \fun{d}_7))
\]
Actually all rewrite sequences in $R_2$ consist of a single step.

First we show that if $R_2$ is totally terminating,
then we cannot have a countable cofinal subset in the algebra used to prove total termination.

\begin{lemma}\label{lem:nocofinal}
  Let $(A, >)$ be a total well-founded monotone $\signature_2$-algebra.
  Suppose that $R_2 \subseteq {\gtalgebra{A}}$.
  Then no countable subset of $A$ is cofinal in $(A, >)$.
\end{lemma}

\begin{proof}
  We show that every $a \in A$ lies above only countably many constants,
  by assigning a different natural number to each of them.

  Suppose that $(A, >)$ is
  a total well-founded monotone $\signature_2$-algebra with
  $R_2 \subseteq {\gtalgebra{A}}$.
  This $\signature_2$-algebra
  comes with interpretations
  $\funinterp{\fun{d}_i}$ for $i < \omega_1$, and
  $\funinterp{\fun{g}_n}$ for $n < \omega$, and
  $\funinterp{\fun{h}_{n, i, j}}$ for $n< \omega$ and $i, j < \omega_1$.

  Let $a \in A$.
  We show that the set
  $X(a) = \{ i < \omega_1
             \mid
            \funinterp{\fun{d}_i} \leq a \}$ is countable.
  For every $b \in A$, we define the set
  \begin{align*}
    N(b) = \{n \in \nat \mid \funinterp{\fun{g}_n}(a, b) \le \funinterp{\fun{g}_{n+1}}(a, b)\}
  \end{align*}

\emph{Step 1.}
We show: for any $b \in A$, $N(b) \neq \emptyset$.
Suppose that this is not the case, so suppose that there exists $b \in A$ with
$N(b) = \emptyset$. Because $>$ is total, we then have for all $n
\in \nat$ that
$\funinterp{\fun{g}_n} (a, b) > \funinterp{\fun{g}_{n+1}} (a,b)$.
Using this, we construct in infinite descending sequence:
  \begin{align*}
    \funinterp{\fun{g}_0}(a, b) > \funinterp{\fun{g}_{1}}(a, b) > \funinterp{\fun{g}_{2}}(a, b) > \ldots
  \end{align*}
 contradicting the well-foundedness of $>$.

 \emph{Step 2.}
 We show: for
$i$ and $j$ with $i <  j < \omega_1$
we have:
if $\funinterp{\fun{d}_j} \le a$, then
   then $N(\funinterp{\fun{d}_i}) \cap N(\funinterp{\fun{d}_j}) = \emptyset$.
Suppose that this is not the case, so suppose that there exists
$n \in \nat$ such that
$n \in N ( \funinterp{\fun{d}_i}$ and
$n \in N(\funinterp{\fun{d}_j})$.
Consider the rule $H_{n, i, j} = l_{n, i, j} \to r_{n,i,j}$ with assignment $\sigma$ with
$\sigma (x) = a$.
Then
\begin{align*}
  \interp[\mbox{}]{l_{n,i,j}}{\sigma} &=
  \funinterp{\fun{h}_{n,i,j}} (
  \funinterp{\fun{d}_j} ,
  \funinterp{\fun{g}_{n}} ( a ,  \funinterp{\fun{d}_i}  ) ,
  \funinterp{ \fun{g}_{n}} (a , \funinterp{\fun{d}_j } )
  ) \\[.5em]
  \interp[\mbox{}]{r_{n,i,j}}{\sigma} &=
   \funinterp{\fun{h}_{n,i,j}} (
    a ,
  \funinterp{\fun{g}_{n+1}} ( a ,  \funinterp{\fun{d}_i}  ) ,
  \funinterp{ \fun{g}_{n+1}} (a , \funinterp{\fun{d}_j } )
  )
\end{align*}
Now every argument on the left-hand side is at most the corresponding argument on the right-hand side:
  \begin{align*}
    \funinterp{\fun{d}_j} & \le a
      && \text{by assumption,} \\
    \funinterp{\fun{g}_n}(a, \funinterp{\fun{d}_i}) & \le \funinterp{\fun{g}_{n+1}}(a, \funinterp{\fun{d}_i})
      && \text{since $n \in N(\funinterp{\fun{d}_i})$,} \\
    \funinterp{\fun{g}_n}(a, \funinterp{\fun{d}_j}) & \le \funinterp{\fun{g}_{n+1}}(a, \funinterp{\fun{d}_j})
      && \text{since $n \in N(\funinterp{\fun{d}_j})$,}
  \end{align*}
This means that the rule does not decrease,
using monotonicity and totality of $>$.
This is in contradiction with the assumption that
$R_2 \subseteq {>}$.
We conclude that indeed
$N(\funinterp{\fun{d}_i}) \cap N(\funinterp{\fun{d}_j}) = \emptyset$.

\emph{Step 3.}
We consider the mapping
$\phi : X(a) \to \nat$ defined by
$i \mapsto \min N(\funinterp{\fun{d}_i})$.
Then $\phi$ is well-defined due to Step 1.
Also, $\phi$ is injective due to Step 2.
Therefore $X(a)$ is countable.

\emph{Finally}, suppose that we have a countable set $S \subseteq A$.
Then, for every $s \in S$ the set $X(s)$ is countable.
Also $\bigcup_{s\in S} X(s)$ is countable.
Since $\omega_1$ is uncountable,
there is $i < \omega_1$ such that
$\funinterp{\fun{d}_i} > s$ for all $s \in S$.
We conclude that no countable subset of $A$ is cofinal in $(A, >)$. \qed
\end{proof}

Next we show that $R_2$ is totally terminating.
The interpretation of the function symbols in $\signature_2$
is not straightforward and was found in interaction with Claude.
We start by introducing the sets that can be used to define the interpretation of the function symbols $\fun{g}_n$.
The idea here is to take an $a < \omega_1$,
and then define for every $b \le a$ a different infinite subset of
$\nat$.
The basis for these to be defined subsets of $\nat$
is the family of sets $B_n$, with $n \in \nat$,
defined by
\begin{align*}
  B(n) = \{ 2^n (2k+1) \mid k \in \nat \}
\end{align*}
For example
\begin{align*}
B_0 &= \{ 1, 3, 5, 7, 9, \ldots\} \\
B_1 &= \{ 2, 6, 10, 14 , \ldots \} \\
B_2 &= \{ 4, 12, 20, 28 , \ldots \}
\end{align*}
If $m \neq n$ then $B_m \cap B_n = \emptyset$.
Now given an $a < \omega_1$,
we wish to select for every $b < a$ a different $B_n$.
We use that for every $a < \omega_1$ there is an injection
$f_a : \{ x \le a \} \to \nat$.
For an $a < \omega_1$ we can now take the set $B_{f_a (b)}$.

We define the sets used in the interpretation of $\fun{g}_n$ as follows:
\begin{align*}
  E(a,b)  & =   \nat &  \mbox{if $a<b< \omega_1$} \\
  E(a,b)  & =  B_{f_a(b)} &  \mbox{if $b \le a < \omega_1$}
\end{align*}
Then if $b \neq b'$, then $f_a (b) \neq f_a (b')$
for any $a < \omega_1$ and hence
$B_{f_a (b)} \cap  B_{f_a (b')} = \emptyset$.

We now proceed by proving that $R_2$ is totally terminating.

\begin{lemma}\label{lem:modeluncountable}
  $R_2$ is totally terminating in $\omega_1$.
\end{lemma}

\begin{proof}
We turn $\omega_1$ into an $\signature_2$-algebra by defining an interpretation of the function symbols. Moreover, we show that using
this interpretation $R_2 \subset <$ with $<$ the usual ordering on $\omega_1$.
The interpretation of the function symbols $\fun{d}_i$ for $i < \omega_1$ is
\begin{align}
    \funinterp{\fun{d}_i} = i
\end{align}
The next step is to define the interpretation of the function symbols
$\fun{g}_n$ for $n < \omega$. We need some preparations.

  For $a,b < \omega_1$, we fix infinite sets $\Eset{a}{b} \subseteq \nat$ such that
    \begin{enumerate}[label=(\roman*), ref=(\roman*)]
    \itemsep0.4em
    \item \label{lem:modeluncountable:empty} $\Eset{a}{b} \cap \Eset{a}{b'} = \emptyset$ whenever $b < b' \le a$, and
    \item $\Eset{a}{b} = \nat$ whenever $b > a$.
  \end{enumerate}
  These sets exist since every $a < \omega_1$ is countable;
  a concrete example has been given above.

  For an infinite set $A \subseteq \nat$ and $n \in \nat$, let $\delta(A, n) = \min \{m \in A \mid m \ge n\} - n$
  be the upward distance from $n$ to the next element of $A$.
  Using this, the interpretation of
  function symbols $\fun{g}_n$ for $n < \omega$ is as follows:
  \begin{align}
    \funinterp{\fun{g}_n}(a, b) &= \omega \cdot (a \natsum b) + \delta(\Eset{a}{b}, n) \;.
  \end{align}
  The function $\funinterp{\fun{g}_n}$ is strictly monotone since $\delta(\Eset{a}{b}, n) < \omega$.
  Moreover,
  \begin{align}
    n \notin \Eset{a}{b} \implies \funinterp{\fun{g}_n}(a, b) > \funinterp{\fun{g}_{n+1}}(a, b)
    \label{eq:gdec}
  \end{align}
  since then $\delta(\Eset{a}{b}, n+1) = \delta(\Eset{a}{b}, n) - 1$.

  It remains to interpret the symbols $\fun{h}_{n,i,j}$.
  Fix $n \in \nat$ and $i < j < \omega_1$, as in rule~\eqref{rule:H}.
  For $a < \omega_1$, we define
  \begin{align*}
    \ivec{u}^a &= (u^a_1, u^a_2, u^a_3) & u^a_1 & = j &
    u^a_2 & = \funinterp{\fun{g}_n}(a, i) &
    u^a_3 & = \funinterp{\fun{g}_n}(a, j) \\
    \ivec{v}^a &= (v^a_1, v^a_2, v^a_3) &
    v^a_1 & = a &
    v^a_2 & = \funinterp{\fun{g}_{n+1}}(a, i) &
    v^a_3 & = \funinterp{\fun{g}_{n+1}}(a, j) \;,
  \end{align*}
  the values of the arguments on the left- and the right-hand side of rule~\eqref{rule:H}
  under the valuation $\sigma(x) = a$.
  For $\ivec{p}, \ivec{q} \in \omega_1^3$, we write $\ivec{p} \le \ivec{q}$ if $p_l \le q_l$ for all $l$,
  and we define $\Sigma(\ivec{p}) = p_1 \natsum p_2 \natsum p_3$.
  We collect three properties of these tuples:
  \begin{enumerate}[label=(\alph*), ref=(\alph*)]
    \item\label{uv:dec}
      \emph{Some component of $\ivec{u}^a$ is greater than the corresponding component of $\ivec{v}^a$.}
      If $a < j$, then $u^a_1 = j > a = v^a_1$.
      Otherwise $i < j \le a$, so $n \notin \Eset{a}{i}$ or $n \notin \Eset{a}{j}$ by~\ref{lem:modeluncountable:empty},
      and hence $u^a_2 > v^a_2$ or $u^a_3 > v^a_3$ by~\eqref{eq:gdec}.
    \item\label{uv:mono}
      \emph{$\ivec{u}^a \le \ivec{u}^{a'}$ whenever $a \le a'$,}
      since $\funinterp{\fun{g}_n}$ is monotone.
    \item\label{uv:key}
      \emph{$\ivec{u}^a \le \ivec{v}^{a'}$ implies $a < a'$.}
      Otherwise $a' \le a$, and~\ref{uv:mono} gives $\ivec{u}^{a'} \le \ivec{u}^a \le \ivec{v}^{a'}$, contradicting~\ref{uv:dec}.
  \end{enumerate}
  The first property is necessary for the rule to decrease,
  and the third is the key to the interpretation of $\fun{h}_{n,i,j}$, defined as follows:
  \begin{align*}
    \funinterp{\fun{h}_{n,i,j}}(\ivec{p}) = \Sigma(\ivec{p}) \natsum \omega^{\psi(\ivec{p})}
    \quad\text{where}\quad
    \psi(\ivec{p}) = \sup \{a \natsum j \natsum 3 \mid a < \omega_1,\ \ivec{u}^a \le \ivec{p}\} \;.
  \end{align*}
  If $\ivec{u}^a \le \ivec{p}$, then $a \le \omega \cdot a \le u^a_2 \le p_2$,
  so $\psi(\ivec{p}) \le p_2 \natsum j \natsum 3$ is countable.
  Since $\psi$ is monotone and $\Sigma$ is strictly monotone (Lemma~\ref{ord:nsum}),
  $\funinterp{\fun{h}_{n,i,j}}$ is strictly monotone.
  For the rule, we have $\psi(\ivec{u}^a) \ge a \natsum j \natsum 3$,
  and $\psi(\ivec{v}^a) \le a \natsum j \natsum 2$ since every $a'$ with $\ivec{u}^{a'} \le \ivec{v}^a$ satisfies $a' + 1 \le a$ by~\ref{uv:key}.
  Every component of $\ivec{v}^a$ is less than $\omega \cdot (a \natsum j + 1) \le \omega^{a \natsum j \natsum 2}$,
  using $a \natsum j + 1 \le \omega^{a \natsum j + 1}$ (Lemma~\ref{ord:expmono}),
  so $\Sigma(\ivec{v}^a) < \omega^{a \natsum j \natsum 2}$ by Lemma~\ref{ord:nsumclosed}.
  Hence
  \begin{align*}
    \funinterp{\fun{h}_{n,i,j}}(\ivec{u}^a)
    \ge \omega^{a \natsum j \natsum 3}
    > \omega^{a \natsum j \natsum 2} \cdot 2
    > \funinterp{\fun{h}_{n,i,j}}(\ivec{v}^a) \;. \tag*{\qed}
  \end{align*}
\end{proof}

\subsection{The Disjoint Union}

We have seen now two TRSs that are totally terminating.
Their algebras used to show total termination are different
with respect to the property of admitting a cofinal set.
This is used to show that without imposing any restriction on
the TRSs, total termination is not modular.

\begin{theorem}\label{thm:nonmodular}
  Without any restriction, total termination is not modular.\footnote{
    The proof uses the axiom of choice in Lemma~\ref{lem:modeluncountable}, to choose the sets $\Eset{a}{b}$.
  }
\end{theorem}

\begin{proof}
  There are totally terminating TRSs $R_1$ and $R_2$ over disjoint signatures,
  with countably many and $\aleph_1$ rules, respectively,
  such that $R_1 \disjointunion R_2$ is not totally terminating.
  The systems $R_1$ and $R_2$, given by the rules~\eqref{rule:F} and~\eqref{rule:H},
  are totally terminating by Lemmas~\ref{lem:modelcountable} and~\ref{lem:modeluncountable}.
  Suppose $R_1 \disjointunion R_2 \subseteq {\gtalgebra{A}}$ for a total well-founded monotone algebra $(A, >)$.
  Then
  $R_1, R_2 \subseteq {\gtalgebra{A}}$,
  so, on the one hand,
  the countable set $\{\funinterp[A]{\fun{c}_n} \mid n \in \nat\}$ is cofinal in $(A, >)$ by Lemma~\ref{lem:cofinal},
  while, on the other hand, by
  Lemma~\ref{lem:nocofinal} no countable set is cofinal in $(A, >)$.
  This is a contradiction; therefore, $R_1 \disjointunion R_2$
  is not totally terminating. \qed
\end{proof}

Since $R_1$ has countably many rules,
the hypothesis in Theorem~\ref{thm:main} cannot be weakened to require only one of the two systems to have countably many rewrite rules.
Theorem~\ref{thm:constants} requires that one of the two systems can have only finitely many non-constant function symbols;
this requirement can neither be dropped nor weakened to allow for countably many non-constant function symbols.

\section{Conclusions}\label{sec:conclusions}

We have answered the question of Ferreira and Zantema:
total termination is modular for systems with countably many rules (Theorem~\ref{thm:main}),
and for the combination of an arbitrary totally terminating system with a system
in whose rules only finitely many non-constant function symbols occur (Theorem~\ref{thm:constants}),
but not in general (Theorem~\ref{thm:nonmodular}).
In all cases, what matters is the cofinality of the algebras in which a system is totally terminating.
This raises the question which sets of regular cardinals arise as the cofinalities of the algebras of a totally terminating system.
The systems of Section~\ref{sec:nonmodular} realize $\{\omega\}$ and $\{\omega_1\}$,
and systems with finitely many non-constant function symbols realize all regular cardinals.
Is there, for instance, a totally terminating system all of whose algebras have cofinality $\aleph_2$?

Modularity is also studied for unions of systems that share symbols, in particular constructors~\cite{kuriharaohuchi1992}.
For total termination, shared constructors cause problems already for finite systems~\cite{ferreirazantema1996}:
the systems $\{\fun{f}(\fun{c}) \to \fun{f}(\fun{d})\}$ and $\{\fun{g}(\fun{d}) \to \fun{g}(\fun{c})\}$,
which share the constants $\fun{c}$ and $\fun{d}$, are both totally terminating,
but by monotonicity and totality, an algebra for their union would need
$\funinterp{\fun{c}} > \funinterp{\fun{d}}$ as well as $\funinterp{\fun{d}} > \funinterp{\fun{c}}$.
In contrast, simple termination is modular for systems with shared constructors~\cite{kuriharaohuchi1992}.
It remains open under which conditions total termination is preserved for such combinations,
for instance when the two systems are totally terminating in algebras that agree on the shared constructors.

\subsubsection*{Acknowledgements.}
The results and proofs in this paper were developed interactively with Claude (Anthropic),
in an extensive exchange of ideas over the course of several months.
The authors have checked all proofs and take full responsibility for the content of this paper.

\bibliographystyle{splncs04}
\bibliography{main}

\end{document}